# Comparison of Semiempirical and Machine Learning Models for Reactor Pressure Vessel Embrittlement at High Fluence

**Authors:** Ryan Jacobs[1], Takuya Yamamoto[2], G. Robert Odette,[2] Dane Morgan[1]

[1] Department of Materials Science and Engineering, University of Wisconsin-Madison, Madison, WI, USA

[2] Mechanical Engineering Department, University of California Santa Barbara, Santa Barbara, CA, USA.

## Abstract

Accurate prediction of reactor pressure vessel (RPV) steel embrittlement at high fluence is critical for informing life extension of existing reactors and design of RPVs for new reactors. Prediction of embrittlement under high-fluence conditions relevant to reactor life extension remains challenging because of the limited availability of service-relevant low-flux, high-fluence data. In this work, we compare four approaches for predicting RPV embrittlement at high fluence: a baseline, naïve alloy-specific linear extrapolation model, the Odette-Wells-Almirall-Yamamoto (OWAY) model, a machine learning (ML) model based on an ensemble of neural networks, and an ML-OWAY hybrid model. We benchmark all four models using alloy-wise leave-out-highest-fluence tests. We show that OWAY performs the best of all the models in its intended high-fluence regime of $>5 \times 10^{19}$ $n/cm^2$, with comparable performance to the ML model and ML-OWAY model at the highest fluence of $10^{20}$ $n/cm^2$. The ML model provides broad predictive ability across any set of composition and irradiation conditions, and the ML-OWAY model generalizes the OWAY model approach to enable prediction of alloys for which no embrittlement data is available. Overall, our results support the complementary use of semiempirical and machine learning modeling of steel embrittlement for high-fluence prediction in irradiated RPV steels and comprise the highest performing RPV embrittlement models presently available.

# 1. Introduction:

Nuclear power is a major source of low-carbon electricity generation in both the US and the European Union,[1–3] and its continued contribution will depend in part on the ability of scientists and engineers to reliably inform life extension of the existing fleet of light water reactors (LWRs). A key permanent component of these reactors is the thick-walled reactor pressure vessel (RPV), which contains the reactor core and must retain adequate fracture resistance over decades of irradiation exposure. Neutron irradiation from the reactor core produces microstructural changes in RPV steels that manifest as an increase in the yield stress and a reduction in fracture toughness. Embrittlement resulting from irradiation is commonly measured by the increase in yield strength ($\Delta\sigma_y$, obtained from tensile tests) or the increase in the ductile-to-brittle transition temperature shift (TTS, obtained from Charpy impact testing). TTS and $\Delta\sigma_y$ depend on both metallurgical variables, such as alloy composition and, to a much lesser extent, product form (e.g., weld vs. plate), and is highly sensitive to irradiation variables, such as temperature, flux, and fluence. Since replacement of the RPV is not economically feasible, understanding and accurately predicting irradiation embrittlement, particularly under the low-flux (about $3 \times 10^{10}$ $n/cm^2$-s) and high-fluence (about $> 5 \times 10^{19}$ $n/cm^2$) conditions indicative of life extension, remains a central issue.[4–6]

The field of RPV embrittlement modeling has advanced rapidly, with various semiempirical,[4,7–9] many ML studies,[10–27] and key reviews[5,28] advancing the state-of-the-art in predicting TTS under a broad range of irradiation and metallurgical conditions. The previously developed Eason-Odette-Nanstad-Yamamoto (EONY)[7] and E900[8] semiempirical models can predict TTS for a general alloy and irradiation condition, and were constructed using carefully chosen equations that well-represent the physics of embrittlement. Recently developed ML models of embrittlement instead construct non-parametric functions that make use of carefully curated embrittlement databases,[16,29] and models like the gradient boosting regression model from Ferreño et al.[16,18] and the ensemble neural network models from Jacobs et al.[17,27] currently have the lowest prediction errors and most physically reliable extrapolation to low flux, high fluence life extension conditions. In particular, the recently developed ensemble neural network from Jacobs et al.,[27] which we call Jacobs26 here, added a physics-motivated flux- and fluence- vs. TTS derivative penalty to the model loss function, successfully overcoming previous challenges of unphysical crossovers of predicted TTS vs. fluence as a function of flux.[17] Despite these advances, prediction of TTS under high-fluence and low-flux conditions indicative of life extension remains particularly important and challenging, where the ability of a given embrittlement model to predict high fluence data for a particular alloy is a very important practical use case.

In this work, we provide detailed assessments of four models for predicting TTS in RPV steels, with a particular emphasis on predicting per-alloy highest fluence values, as this test is highly relevant for understanding the embrittlement of an alloy of interest for life extension given that TTS must be reported for all surveillance alloy steels. The first is a naïve linear model, which provides a simple baseline by linearly extrapolating TTS versus fluence for a given alloy. The second is the Odette-Wells-Almirall-Yamamoto (OWAY) model, which is intended for high-fluence prediction when intermediate fluence alloy-specific embrittlement data is available.[4] The third is Jacobs26, an ensemble neural network model trained with physics-aware flux and fluence derivative penalties that is designed to provide broad predictive capability across alloy compositions and irradiation conditions.[27] The fourth is ML-OWAY, a hybrid model intended for cases where alloy-specific embrittlement data are not available. ML-OWAY uses the Jacobs26 ML model to predict TTS for the alloy under study at an intermediate fluence, with the same linear TTS vs. fluence dependence indicative of the OWAY model to extrapolate to high fluence. Overall, we find that OWAY provides the most reliable predictions of TTS in the intermediate-to-high fluence range of $>5\times10^{19}$ $n/cm^2$ for alloys present in the database, OWAY, Jacobs26 and ML-OWAY provide comparable predictions at $10^{20}$ $n/cm^2$, and the ML-OWAY model essentially reproduces the OWAY model errors for alloys with sufficient high fluence data for use in fitting and also provides OWAY-like behavior to generalized alloys not present in the database or alloys with insufficient high fluence data to make a linear fit prediction. Taken together, these models form a robust and easy-to-use (see **Data and Code Availability**) suite of models relevant for predicting alloy life extension behavior.

# 2. Data and Methods

## 2.1 Overview of the database used in this work

In this work, we use the combined embrittlement database developed in our recent studies of RPV embrittlement modeling.[17,27,29] A detailed description of this database is given in our previous work, and here we briefly summarize its key aspects. The database contains surveillance TTS data together with test reactor hardening and TTS data from the UCSB, Plotter, RADAMO, and related sources. The principal surveillance subset considered here is the Plotter database. In the leave-out-highest-fluence analyses (described more in **Section 2.2**), there are 624 unique Plotter surveillance alloys. Restricting the analysis to alloys with a maximum fluence of $3 \times 10^{19}$ $n/cm^2$ or greater reduces the number to 242 alloys, of which 81 are part of the US reactor fleet. This high fluence subset of the surveillance alloys is particularly useful because it enables direct alloy-wise comparison of the models in a regime where high-fluence extrapolation is relevant.

## 2.2 Model assessment

A main goal of this work is to assess how our models compare based on per-alloy high-fluence prediction. For each alloy, we evaluate model performance using leave-out-highest-fluence tests, as this test is relevant to assessing models for life extension of a particular alloy used in a particular reactor. For each alloy, the highest-fluence surveillance TTS point is removed and used as the test point, while the remaining lower-fluence data are used for model training. Note, the naïve linear and OWAY models only use data pertaining to a single alloy for fitting. In contrast, the Jacobs26 and ML-OWAY models make use of the remainder of the database, except the left out highest fluence surveillance test point. Therefore, to evaluate the left out highest fluence predictions for Jacobs26 and ML-OWAY, a new fit of the Jacobs26 model was performed for every alloy to prevent data leakage of that alloy’s highest fluence point to the underlying ML model. Leave-out-highest fluence surveillance data is a particularly relevant test because in practical use one often has intermediate-fluence surveillance information and wishes to predict a future higher-fluence surveillance TTS value. We also extend this analysis by varying the fluence cutoff of the alloys included in the test set, thereby examining how model performance changes as the assessment is pushed to focus only on data in the regime of highest fluences.

## 2.3 Model details

The first model considered is a simple naïve linear model (see **Figure 1**). This model serves as a baseline for comparison to more sophisticated embrittlement models. For a given alloy, the available TTS values are fit as a function of fluence, and the resulting linear relation is used to extrapolate to the desired fluence. We find that fitting TTS to fluence in base-10 log space results in significantly better fits than fitting in linear fluence space, and therefore fits to log fluence are used throughout this work. If fewer than two usable data points remain after leaving out the highest fluence surveillance point, the alloy is excluded from our analysis based on insufficient data. While this model obviously lacks chemistry-based information and should not be viewed as a general-purpose embrittlement model, it provides a useful baseline for understanding how much predictive power is gained by the more complex models described below.

The second model we discuss is the OWAY model (see **Figure 1**), which is the principal semiempirical high-fluence model examined in this study. First proposed by Odette et al. in 2019, the OWAY model makes use of an ATR2 chemistry factor expression, which depends on the alloy composition for Cu, Ni, Mn, Si, and P, and combines this information with surveillance or intermediate-fluence TTS information to construct a high-fluence TTS prediction. The OWAY model relies on an assumption from embrittlement physics that the TTS is flux-independent beyond a certain fluence, and the TTS is linear with fluence in this regime. Therefore, the OWAY-predicted TTS uses the TTS database values above a given fluence cutoff, combined with a linear fit to the ATR2 chemical factor prediction to extrapolate to the desired fluence. A key limitation of the OWAY model is that it preforms best using measured intermediate data of a particular alloy to construct the linear trend and predict TTS. An extension of the OWAY model to alloys with no intermediate and high fluence data using an ML predictor is described more below as the ML-OWAY model. The OWAY model as used in this work includes the following steps:

I. Derivation of a composition-dependent irradiation hardening ($\Delta\sigma_y$) expression, or chemistry factor (CF), by least square fitting the $\Delta\sigma_y$ for 50 RPV steels, irradiated in the ATR2 irradiation experiment, at 292°C and a flux of $3.68 \times 10^{12}$ n/cm$^2$-s, to a fluence of $1.38 \times 10^{20}$ n/cm$^2$ (E> 1 MeV).[4] This chemistry factor (CF) is given by:

$$
\begin{aligned}
&\mathrm{CF}\left(\Delta\sigma_{\mathrm{y}}(\mathrm{ATR2})\right) = 127.538 + 570.314(\max(0, \mathrm{Cu}_{eff} - \mathrm{Cu}_{min})) + \\
&[504.807(\max(0, \mathrm{Cu}_{eff} - \mathrm{Cu}_{min})) + 82.764](\mathrm{Ni} - 0.75) + 20.699(\mathrm{Mn} + \\
&1.2\mathrm{Si}) + 1481.190(1 - 3.731(\max(0, \mathrm{Cu}_{eff} - \mathrm{Cu}_{min}))(\max(0, (\mathrm{P} - \mathrm{P}_{min})) \quad \text{Eq. 1}
\end{aligned}
$$

where $Cu_{min} = 0.04$, $Cu_{eff} = \min(Cu, Cu_{max})$, $Cu_{max} = 0.24$, and $P_{min} = 0.004$, and Cu, Mn, Ni, Si and P are the composition of these elements in the RPV steel, in weight percent.

II. Adjust the ATR2 chemistry factor to the irradiation temperature using linear interpolation or extrapolation between 255 and 292 °C. The fitted relationship between the hardening values at these two temperatures is

$$\Delta\sigma_{\mathrm{y},255} = 1.407\Delta\sigma_{\mathrm{y},292} - 0.0005029(\Delta\sigma_{\mathrm{y},292})^2.$$

$$\Delta\sigma_y(T_i) = \Delta\sigma_{\mathrm{y},292} + \frac{T_i - 292}{255 - 292}(\Delta\sigma_{\mathrm{y},255} - \Delta\sigma_{\mathrm{y},292}) \qquad \text{Eq. 2}$$

Temperatures are in °C and hardening values are in MPa.

III. Converting $\Delta\sigma_y$ to TTS using TTS = $0.00067\Delta\sigma_y^2 + 0.49\Delta\sigma_y$ from the work of Jacobs et al.[17]

IV. Invoking the observed embrittlement physics that the effect of flux between the ATR2 irradiation ($\approx 3.68 \times 10^{12}$ n/cm$^2$-s) and average low flux surveillance conditions ($\approx 1.5 \times 10^{11}$ n/cm$^2$-s) is negligible for low to intermediate Ni steels.[4,30–32]

V. Fit the surveillance and ATR2 data, exploiting the observation of a linear fluence dependence of TTS between intermediate ($\approx 3 \times 10^{19}$ n/cm$^2$) and the high ATR2 fluence ($\approx 1.38 \times 10^{20}$ n/cm$^2$).[4,32]

VI. Assess the resulting statistics of the linear TTS fit at a chosen high fluence value, for example $> 5 \times 10^{19}$ n/cm$^2$.

Next, we discuss the Jacobs26 ML model from our previous work.[27] The Jacobs26 model is an ensemble neural network model for TTS prediction that builds on our previous model first published in 2023.[17] Like our earlier ML model, Jacobs26 is intended to capture nonlinear relationships among alloy chemistry, irradiation conditions, and TTS response over the broad combined embrittlement database. Compared to our earlier model, Jacobs26 includes several improvements motivated by shortcomings identified in our previous work, especially with respect to high-fluence trend behavior and extrapolation. More specifically, the model incorporates improved physics-informed behavior, updated feature choices, and modifications intended to produce more physically reasonable trends of TTS with flux and fluence. As in our earlier ML work, an important motivation for Jacobs26 is generality. Unlike OWAY, which is a targeted high-fluence model for a particular alloy, Jacobs26 is intended to serve as a broadly applicable predictor for alloys that may or may not have any established embrittlement data. This makes Jacobs26 especially relevant when one seeks a unified model over many compositions and irradiation conditions.

Finally, we describe a hybrid ML-OWAY model (see **Figure 1**), which fuses the Jacobs26 model predictions for a general alloy with the OWAY semiempirical model. The purpose of ML-OWAY is to generalize OWAY-style prediction, that is, ensuring linear behavior of TTS vs. fluence beyond a desired intermediate fluence, when alloy-specific database information is not available. Instead of directly querying a database value at intermediate fluence, the Jacobs26 model is used to predict that data point, since, in general, experimental data may not be available. Then, the same ATR2 chemistry factor expression used in OWAY is used to predict TTS at the ATR2 condition. Finally, a linear relationship between the Jacobs26 intermediate fluence prediction and the ATR2 chemistry factor value is made, and the TTS at the fluence of interest predicted using this linear fit. Note, the ML-OWAY model is also applicable to alloys which have embrittlement data, and any other high fluence surveillance TTS data can also be used in the linear fit along with the Jacobs26 predicted point and the ATR2 point, as shown in **Figure 1**.

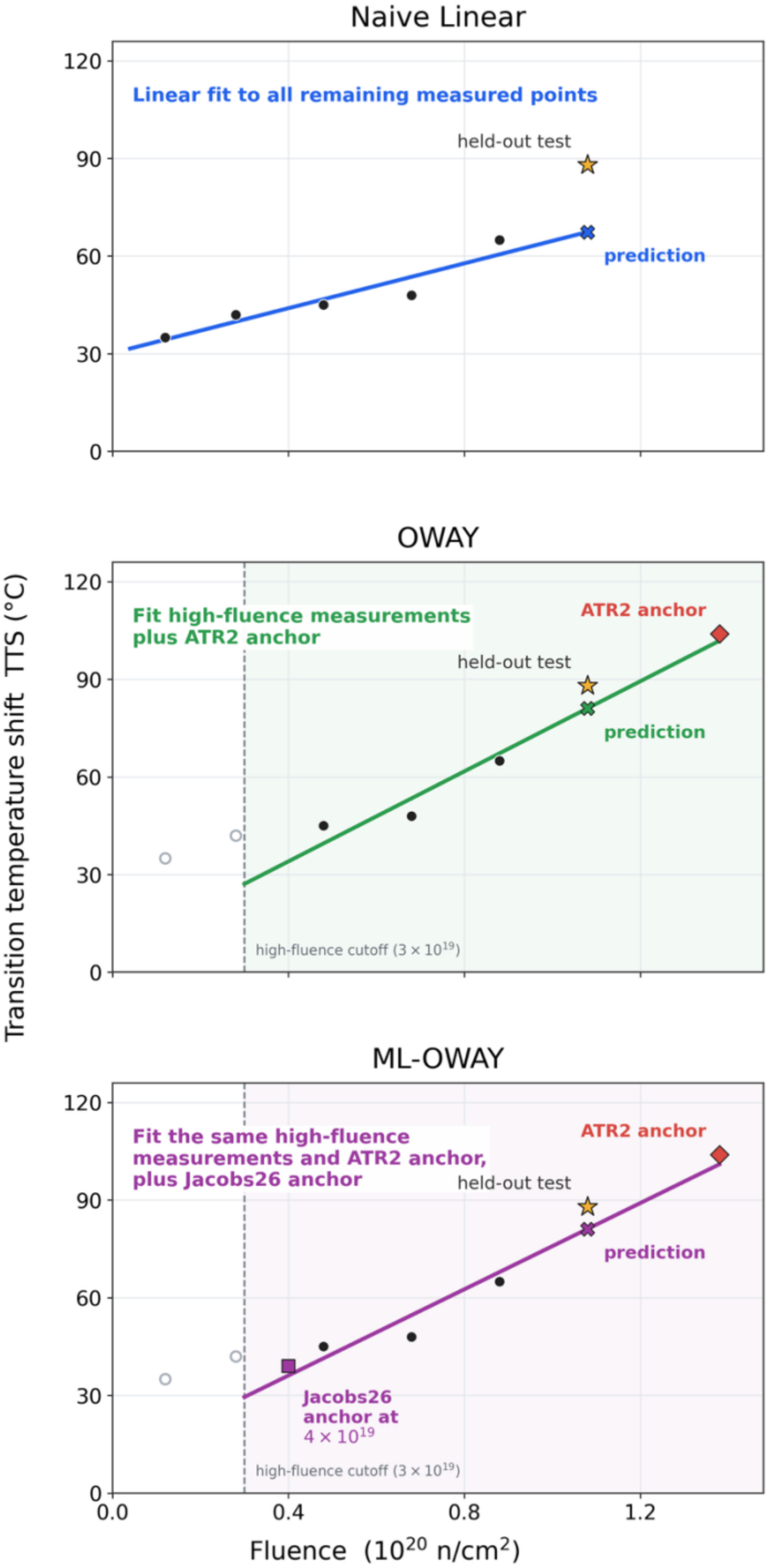

**Figure 1.** Schematic illustrations of the Naïve Linear (top), OWAY (middle) and ML-OWAY (bottom) model fitting and highest surveillance fluence point evaluation used in this work. The top panel illustrates a linear-fluence illustrative fit, while the evaluated naïve linear model uses log10(fluence).

# 3. Results and Discussion

## 3.1 Chemistry factor performance underlying the OWAY model

Here, we show the performance of the ATR2 chemistry factor model underlying the OWAY model. The OWAY model also has important implications to the performance of the ML models from the works of Jacobs et al.,[17,27] both in terms of providing empirical and physical justification for the derived results, and as a basis to create synthetic data sets to aid in improving the accuracy of extrapolations beyond the measured TTS database. The predicted versus measured results for the ATR2 CF expression are shown in **Figure 2**. From **Figure 2**, it is evident the ATR2 CF has small prediction error, where we find a mean absolute error (MAE) of 10.9 °C, and standard deviation of the residuals of 13.1 °C. Further, conducting 5-fold random cross-validation of the ATR2 CF expression, re-fitting the parameters on 80% of the data in each fold, resulted in an average MAE of 15.89 +/- 3.31 MPa, which corresponds to 13.02 +/- 2.78 °C. Overall, these cross-validation tests demonstrate that the ATR2 CF expression is not significantly overfit.

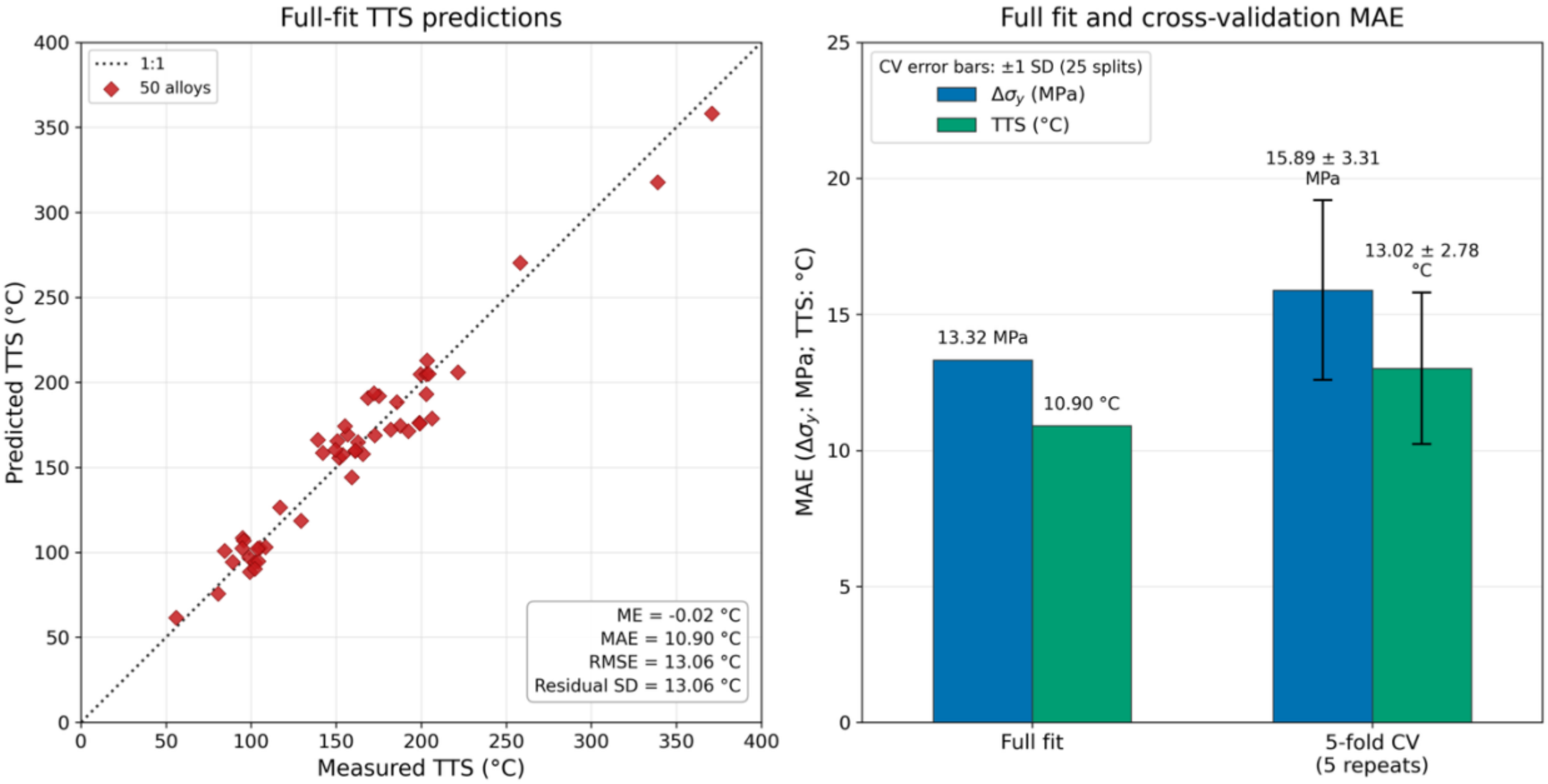

**Figure 2.** OWAY CF predictions of ATR2 TTS values for 50 RPV steels. Left: parity plot of predicted vs. measured TTS. Right: Summary of full fit and 5-fold cross validation results.

## 3.2 Demonstration of model use: embrittlement curves

In this section, we provide an illustration of the use of the OWAY, Jacobs26 and ML-OWAY models to generate embrittlement (i.e., TTS vs. fluence) curves. **Figure 3** contains embrittlement curves of four different illustrative alloys from the database. The Jacobs26 model well-predicts the database points, ATR2 CF point, and shows higher TTS prediction for low life extension flux (solid red lines) vs. high ATR2 flux condition (dashed red lines), and can predict TTS over a broad range of composition and irradiation conditions. The OWAY and ML-OWAY models are meant for high fluence (e.g., $>3 \times 10^{19}$ $n/cm^2$) predictions. By design, the OWAY model has no flux dependence, so only the database flux (solid green line) is shown for simplicity. At the database flux value for each alloy, the OWAY and ML-OWAY models have very similar predictions. The ML-OWAY model, like the Jacobs26 model, provides flux-dependent predictions, where the TTS vs. fluence behavior at high flux and fluence tends to closely follow the Jacobs26 results, but with strictly linear TTS vs. fluence behavior. Note that high residuals for OWAY and ML-OWAY at lower fluences (i.e., $< 3 \times 10^{19}$ $n/cm^2$) are neither not surprising nor a concern, as the embrittlement behavior is not linear at low fluence, and the OWAY and ML-OWAY models are meant to only be applied at high fluence conditions. Embrittlement curves for all surveillance alloys are available as part of the **Data and Code Availability**.

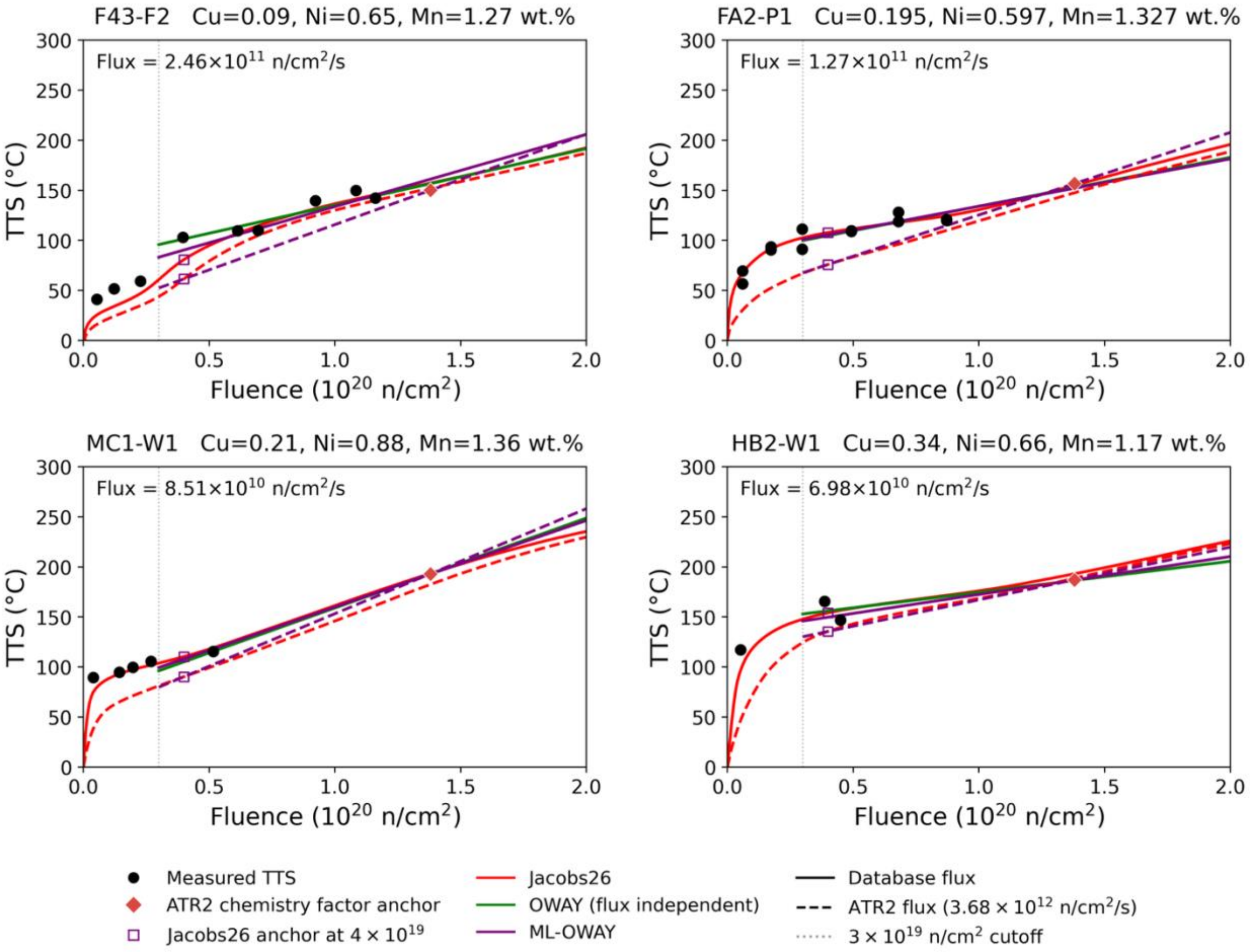

**Figure 3.** Illustrative embrittlement curves (TTS vs. fluence) of alloys with varying compositions. In each plot, the black circles are the database TTS values, and the red diamond is the calculated ATR2 CF point. The solid lines are model predictions at the stated database alloy flux, and the dashed lines are model predictions at ATR2 flux of $3.68 \times 10^{12}$ n/cm$^2$-s. The red, green and purple lines correspond to model predictions from the Jacobs26, OWAY and ML-OWAY models, respectively.

## 3.3 Leave-out-highest-fluence alloy-specific predictions

Here, we assess the ability of the four models to provide reliable alloy-specific TTS predictions for the highest-fluence surveillance data point of each Plotter alloy. There is a total of 624 Plotter alloys. Focusing on just alloys with a maximum fluence point of $3 \times 10^{19}$ n/cm$^2$ or greater reduces the number to 242 alloys. However, since we are evaluating the performance of these models by leaving out the highest fluence points, not all 242 alloys have sufficient high fluence data to create the needed linear trends for each model. For example, of the 242 alloys with data that meet the fluence cutoff of $3 \times 10^{19}$ n/cm$^2$, while the OWAY model can generally be used to make predictions for all of them, our evaluation of the performance of the OWAY model is limited to 120 alloys which have at least two data points (e.g., one surveillance point and the ATR2 point) remaining after the highest fluence point is held out for testing. **Figure 4** contains a histogram of the predicted TTS mean absolute error (MAE) for the naïve linear model (blue data), OWAY model (green data), the Jacobs26 model (red data), and the ML-OWAY model (purple data) of the highest fluence point for each of the 242 alloys for Jacobs26 and ML-OWAY, 120 for OWAY, and 215 for naïve linear. Overall, OWAY, Jacobs26 and ML-OWAY all do comparably well at predicting the highest fluence TTS value, though OWAY has the lowest average MAE over all alloys of just 8.8 °C vs. the average MAE of 10.2 °C for Jacobs26 and average MAE of 9.9 °C for ML-OWAY. These values are all an improvement over the baseline naïve linear model, with an average MAE of 14.2 °C and many cases of alloys with high TTS errors. If we restrict our analysis to the same set of alloys applicable to all four models (bottom panel in **Figure 4**), this amounts to 118 alloys (the two additional OWAY-eligible alloys, JPP-P18 and SO1-P2, lack two distinct remaining fluences for enabling use of the naïve linear model). In this case, the errors are more similar, though OWAY still has the lowest MAE and the naïve linear model has the highest MAE, and ML-OWAY and Jacobs26 are very comparable.

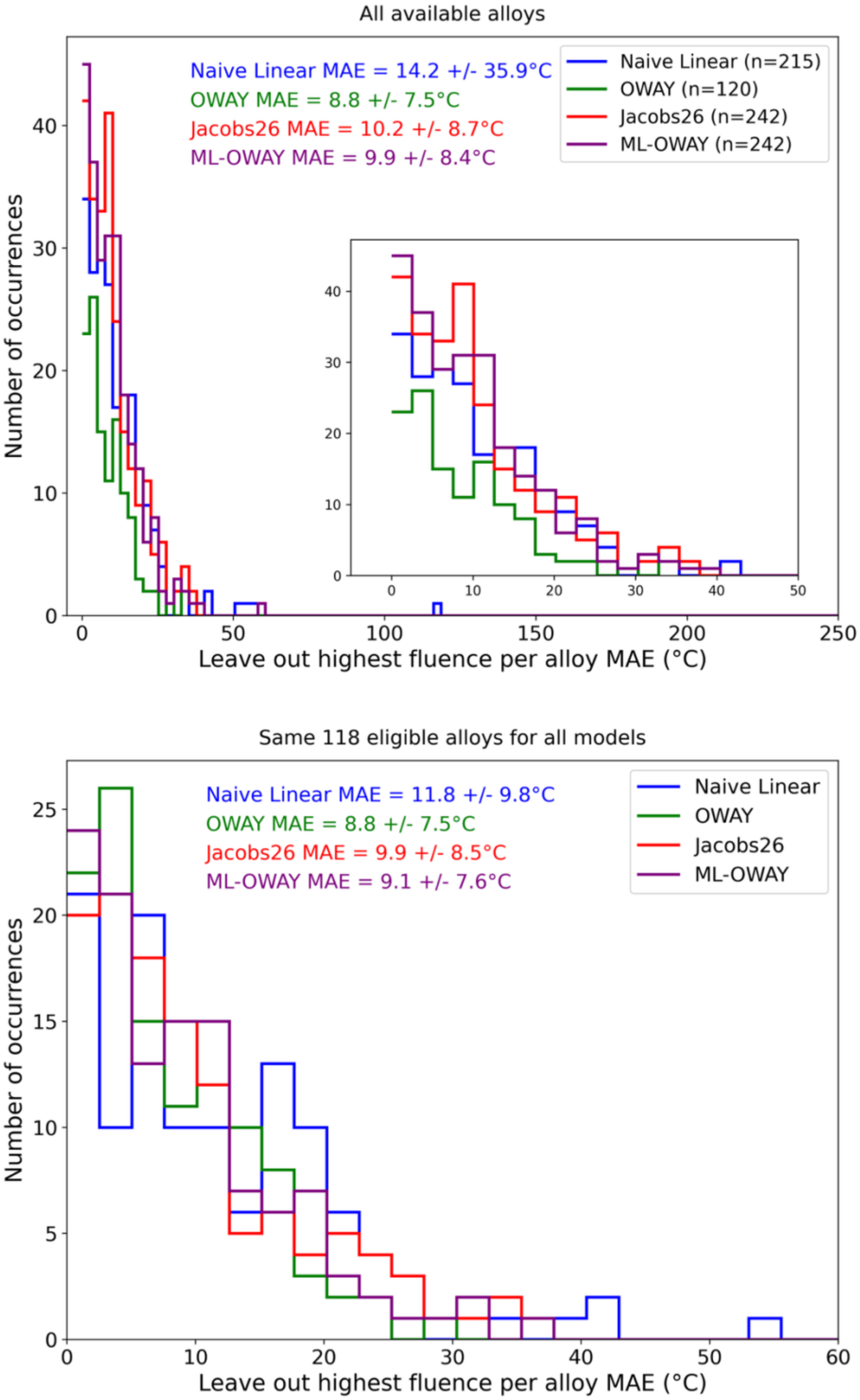

**Figure 4.** (Top) Histogram of absolute TTS errors in the leave out highest fluence test for Plotter alloys. Only alloys with maximum fluence equal or greater than $3 \times 10^{19}$ $n/cm^2$ were considered. 242 alloys are considered for the Jacobs26 and ML-OWAY models, 215 for the naïve linear model, and 120 for the OWAY model. (Bottom), the same analysis, but restricted to the subset of 118

alloys for which all four models can all be evaluated. The model error values report MAE ± standard deviation of the alloy errors.

## 3.4 Dependence of performance on fluence cutoff

In this section, we extend the analysis provided in **Figure 4** and vary the fluence cutoff of alloys considered in the leave out highest fluence TTS prediction. In **Figure 5**, we plot the average per-alloy highest fluence TTS prediction for the naïve linear model (blue points), OWAY model (green points), Jacobs26 model (red points), and ML-OWAY model (purple points) with the maximum fluence cutoff varying from $3 \times 10^{19}$ n/cm$^2$ up to $10^{20}$ n/cm$^2$. We find that the OWAY model performs best for maximum fluence ranges of $3 \times 10^{19}$ to $9 \times 10^{19}$ n/cm$^2$. Over this same range, the Jacobs26 and ML-OWAY models show comparable performance. All of the models perform roughly the same, at least on average, at the maximum fluence cutoff of $10^{20}$ n/cm$^2$. The naïve linear model performs worse than either OWAY, Jacobs26 or ML-OWAY, which is not surprising, but provides a useful performance baseline in the absence of any more sophisticated embrittlement model.

We further compare the OWAY and ML-OWAY models on just the subset of 120 alloys for which the OWAY model can be evaluated. This comparison effectively decouples perceived model performance differences resulting from the subset of alloys considered and the actual modeling approach. When considering the same set of alloys, we find that the typical per-alloy MAE difference of OWAY and ML-OWAY is less than a degree, regardless of the fluence cutoff. This result makes sense: ML-OWAY uses the same fitting procedure as OWAY, but adds the Jacobs26 predicted point to the fit. Therefore, on the subset of alloys applicable to OWAY, the fits and predictions between these two models will be very similar. The power of ML-OWAY is that, like Jacobs26, it can be applied to any composition or irradiation condition, and does not rely on prior knowledge of TTS values for a given alloy to conduct the linear fit.

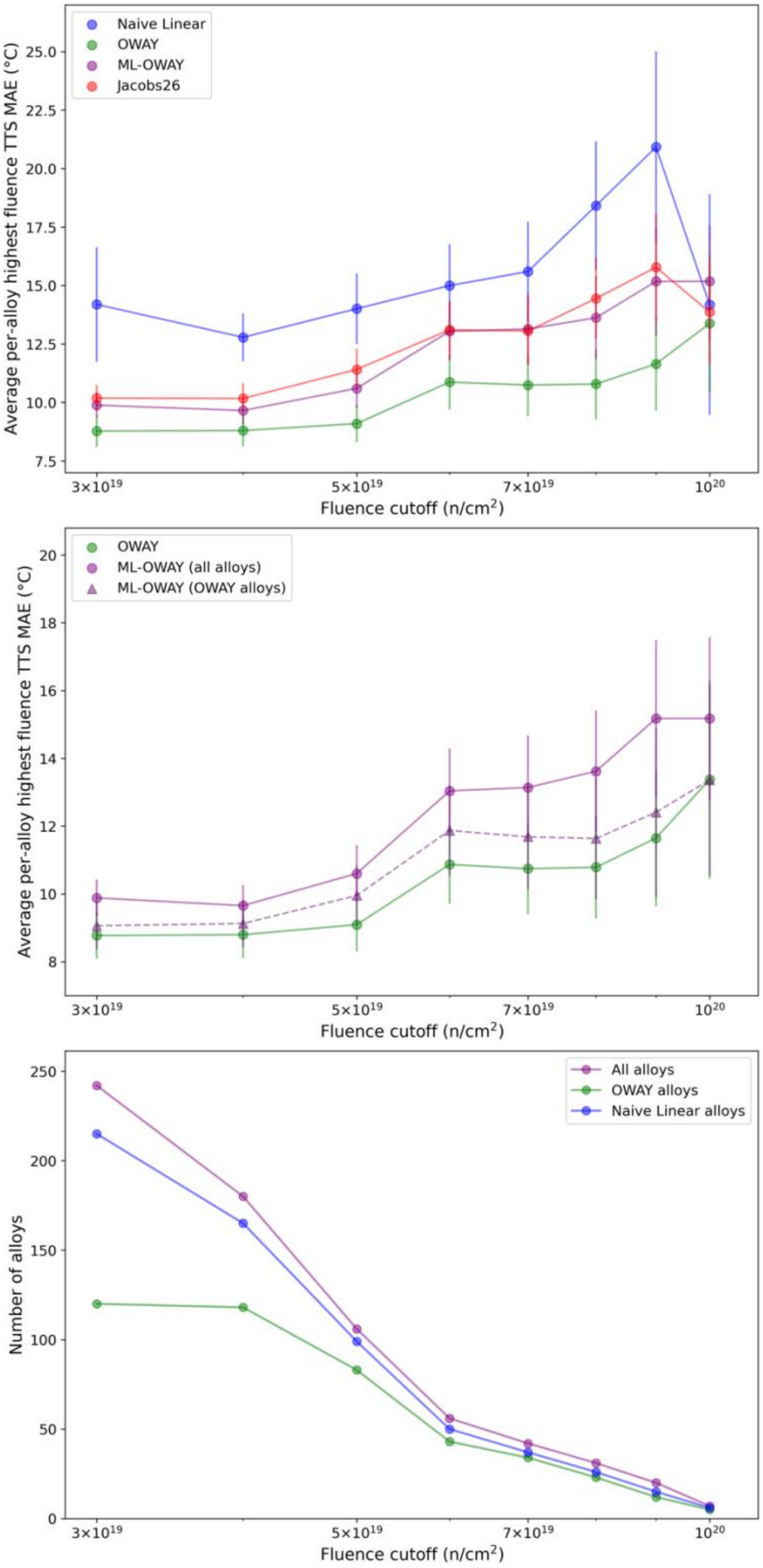

**Figure 5.** (Top) MAE of highest-fluence TTS predictions versus the minimum held-out fluence cutoff. The data points are the average TTS predictions over all considered surveillance alloys, and the error bars are the standard error in the mean for all alloys present for a given fluence cutoff.

242 alloys are considered for the Jacobs26 and ML-OWAY models, 215 for the naïve linear model, and 120 for the OWAY model. (Middle) Comparison of the ML-OWAY and OWAY models based on the subset of alloys considered. (Bottom) Number of considered surveillance alloys as a function of fluence cutoff.

## 3.5 Life extension predictions using OWAY and ML-OWAY

Next, we compare TTS predictions of life extension (flux of $3 \times 10^{10}$ $n/cm^2$-s) using the OWAY and ML-OWAY models. **Figure 6** plots these TTS predictions at the 2, 6 and $10 \times 10^{19}$ $n/cm^2$ fluence conditions corresponding to, in some cases, very approximate 60-year, 80-year and maximum reactor lifetime. All predictions of the US reactor fleet alloys using these models are provided in the **Data and Code Availability**. While there are 624 Plotter alloys, 328 of them belong to the US reactor fleet, and 81 of these have fluences greater than the chosen $3 \times 10^{19}$ $n/cm^2$ fluence cutoff for the OWAY model. From **Figure 6**, it is very encouraging that the results are nearly identical. More specifically, the mean +/- standard deviation of the distribution range of TTS predictions across all 81 alloys using OWAY (ML-OWAY) is 93.0 +/- 39.6 (93.4 +/- 38.9) °C, thus, the mean TTS difference between OWAY and ML-OWAY is only 0.3 +/- 4.3 °C. As the target fluence is lowered, there is slightly more spread in the predictions of OWAY vs. ML-OWAY relative to the actual predictions. For example, at a target of $2 \times 10^{19}$ $n/cm^2$ fluence, the mean +/- standard deviation of the distribution range of TTS predictions for OWAY (ML-OWAY) is 46.2 +/- 43.5 (46.5 +/- 39.4) °C, where the mean TTS difference between the two models is 0.2 +/- 12.6 °C. These findings further reinforce the two models give highly similar predictions under low flux, high fluence life extension conditions. The ML-OWAY model is useful for arbitrary alloy compositions.

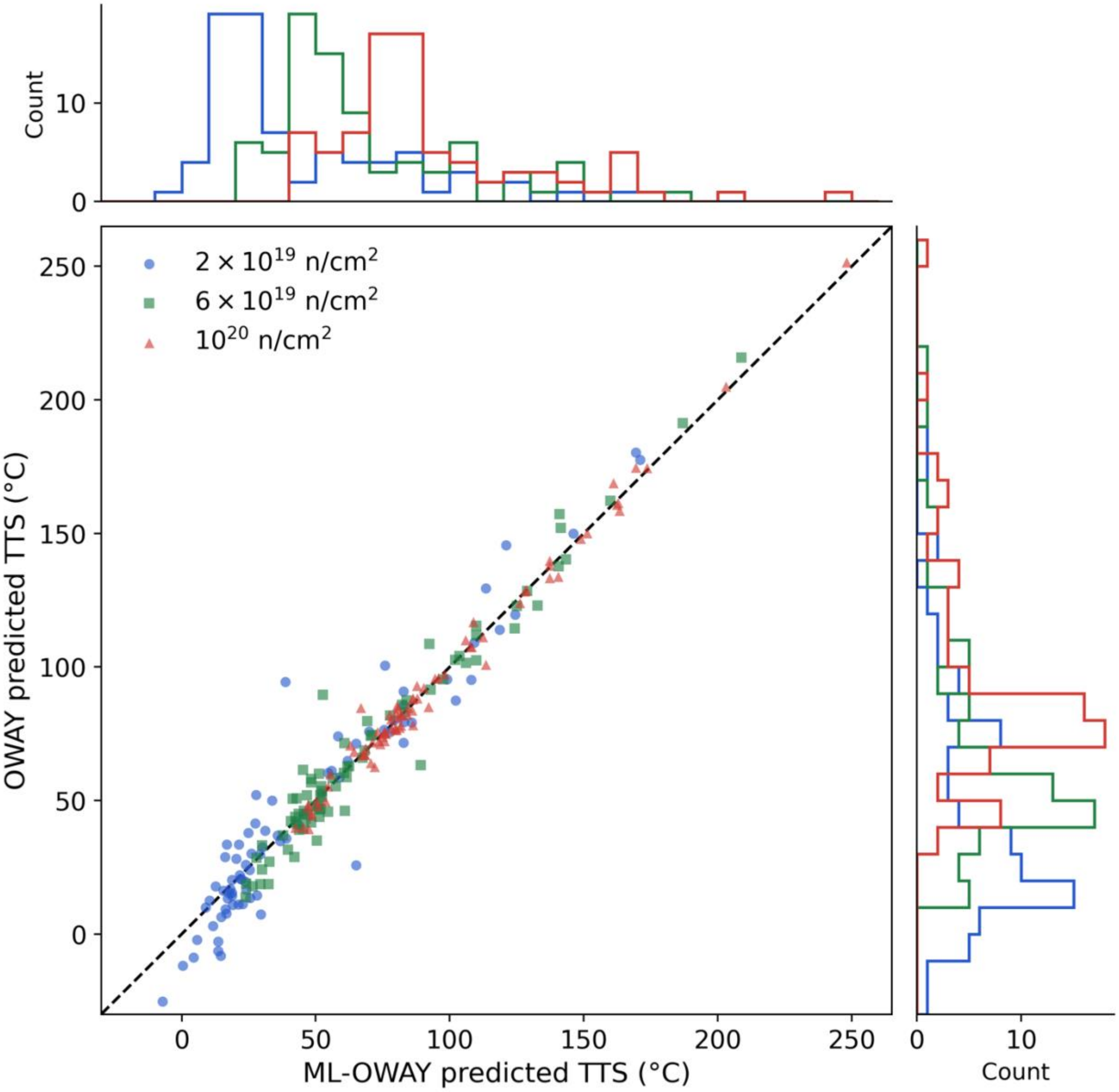

**Figure 6.** Comparison of OWAY vs. ML-OWAY life extension predictions for alloys in the US reactor fleet. Only showing data of 81 alloys that have fluences greater than the chosen $3 \times 10^{19}$ n/cm$^2$ fluence cutoff for the OWAY model.

# 4. Summary and Conclusions

In this work, we compared four models for predicting irradiation embrittlement in reactor pressure vessel steels: a naïve alloy-specific linear extrapolation model, the OWAY model, the ensemble neural network Jacobs26 model, and the hybrid ML-OWAY model. The four models considered here each have a distinct role. If a user wants a general model to predict TTS across multiple irradiation conditions and alloy types, including alloys that may not be in the present embrittlement database, Jacobs26 is likely the best choice because it contains the broadest alloy embrittlement information and can extrapolate across different alloy and irradiation spaces better than the alloy-targeted models. If, instead, the user is focused on a single alloy system that has sufficient embrittlement data and is interested specifically in high-fluence prediction (e.g., $>5\times10^{19}$ $n/cm^2$), then OWAY is likely the best model. If the user is focused on a system with no known embrittlement data but still wants the simplicity and high-fluence linear extrapolation behavior of OWAY, then ML-OWAY is likely the best option because it combines the broader predictive capability of Jacobs26 with the OWAY high-fluence linear dependence. Finally, the naïve linear model is best viewed as a baseline or fallback model when only alloy-specific data are available and more sophisticated embrittlement models cannot be used. In total, these embrittlement models are the most accurate and reliable models presently available for low flux, high fluence life extension modeling, and are free to use (see **Data and Code Availability**) by any practitioner.

**Acknowledgements:** This work was funded by the US Department of Energy (DOE) Nuclear Energy University Program (NEUP) under award number DE-NE0009143.

**Ethical statement:** The authors have no conflicts of interest to declare.

**Data and Code Availability:** All data and codes required to reproduce the findings of this work are available on Github: https://github.com/uw-cmg/RPV_model_benchmarking. All models and associated analysis can be run on Google Colab using the notebook in the Github repository.

## References

[1] International Atomic Energy Agency, Nuclear Share of Electricity Generation in 2024, (2024). https://doi.org/https://pris.iaea.org/pris/worldstatistics/nuclearshareofelectricitygeneration.aspx.

[2] World Nuclear Association, Nuclear Power in the USA, (2024). https://doi.org/https://world-nuclear.org/information-library/country-profiles/countries-t-z/usa-nuclear-power.

[3] Eurostat, Nuclear energy statistics, (2025). https://doi.org/https://ec.europa.eu/eurostat/statistics-explained/index.php?title=Nuclear_energy_statistics.

[4] G.R. Odette, T. Yamamoto, T.J. Williams, R.K. Nanstad, C.A. English, On the history and status of reactor pressure vessel steel ductile to brittle transition temperature shift prediction models, Journal of Nuclear Materials 526 (2019) 151863. https://doi.org/10.1016/j.jnucmat.2019.151863.

[5] D. Morgan, G. Pilania, A. Couet, B.P. Uberuaga, C. Sun, J. Li, Machine learning in nuclear materials research, Curr. Opin. Solid State Mater. Sci. 26 (2022). https://doi.org/10.1016/j.cossms.2021.100975.

[6] B. Bohanon, P. Wei, A. Foster, L. Bazar, Y. Zhang, D. Spearot, M. Bachhav, L. Capolungo, A. Aitkaliyeva, A critical review of irradiation-induced changes in reactor pressure vessel steels, Progress in Nuclear Energy 174 (2024) 105276. https://doi.org/10.1016/j.pnucene.2024.105276.

[7] E.D. Eason, G.R. Odette, R.K. Nanstad, T. Yamamoto, A physically-based correlation of irradiation-induced transition temperature shifts for RPV steels, Journal of Nuclear Materials 433 (2013) 240–254. https://doi.org/10.1016/j.jnucmat.2012.09.012.

[8] ASTM International (2015) Standard Guide for Predicting Radiation-Induced Transition Temperature Shift in Reactor Vessel Materials, E900-15, 2015. https://doi.org/10.1520/E0900-15.

[9] D. Ferreño, M. Kirk, M. Serrano, J.A. Sainz-Aja, Assessment of the Generalization Ability of the ASTM E900-15 Embrittlement Trend Curve by Means of Monte Carlo Cross-Validation, Metals (Basel). 12 (2022) 481. https://doi.org/10.3390/met12030481.

[10] S.M. Obraztsov, G.A. Birzhevoi, Y. V. Konobeev, V.A. Pechenkin, V.I. Rachkov, Neuronet analysis of the effect of alloying elements on the radiation embrittlement of VVÉR-440 vessel materials, Atomic Energy 101 (2006) 809–815. https://doi.org/10.1007/s10512-006-0173-6.

[11] N. Castin, L. Malerba, R. Chaouadi, Prediction of radiation induced hardening of reactor pressure vessel steels using artificial neural networks, Journal of Nuclear Materials 408 (2011) 30–39. https://doi.org/10.1016/j.jnucmat.2010.10.039.

[12] H. Takamizawa, H. Itoh, Y. Nishiyama, Statistical analysis using the Bayesian nonparametric method for irradiation embrittlement of reactor pressure vessels, Journal of Nuclear Materials 479 (2016) 533–541. https://doi.org/10.1016/j.jnucmat.2016.07.035.

[13] J. Mathew, D. Parfitt, K. Wilford, N. Riddle, M. Alamaniotis, A. Chroneos, M.E. Fitzpatrick, Reactor pressure vessel embrittlement: Insights from neural network modelling, Journal of Nuclear Materials 502 (2018) 311–322. https://doi.org/10.1016/j.jnucmat.2018.02.027.

[14] G.G. Lee, M.C. Kim, B.S. Lee, Machine learning modeling of irradiation embrittlement in low alloy steel of nuclear power plants, Nuclear Engineering and Technology 53 (2021) 4022–4032. https://doi.org/10.1016/j.net.2021.06.014.

[15] Y. chen Liu, H. Wu, T. Mayeshiba, B. Afflerbach, R. Jacobs, J. Perry, J. George, J. Cordell, J. Xia, H. Yuan, A. Lorenson, H. Wu, M. Parker, F. Doshi, A. Politowicz, L. Xiao, D. Morgan, P. Wells, N. Almirall, T. Yamamoto, G.R. Odette, Machine learning predictions of irradiation embrittlement in reactor pressure vessel steels, NPJ Comput. Mater. 8 (2022) 1–11. https://doi.org/10.1038/s41524-022-00760-4.

[16] D. Ferreño, M. Serrano, M. Kirk, J.A. Sainz-aja, Prediction of the Transition-Temperature Shift Using Machine Learning Algorithms and the Plotter Database, Metals (Basel). 12 (2022) 1–24. https://doi.org/10.3390/met12020186.

[17] R. Jacobs, T. Yamamoto, G.R. Odette, D. Morgan, Predictions and uncertainty estimates of reactor pressure vessel steel embrittlement using Machine learning, Mater. Des. 236 (2023) 112491. https://doi.org/10.1016/j.matdes.2023.112491.

[18] D. Ferreño, M. Erickson, M. Kirk, J.A. Sainz-Aja, Machine learning assessment of the importance of unirradiated yield strength as a variable in embrittlement trend forecasting, International Journal of Pressure Vessels and Piping 214 (2025) 105444. https://doi.org/10.1016/j.ijpvp.2025.105444.

[19] Y. Hashimoto, M. Kirk, Charpy V-notch energy prediction for irradiated reactor pressure vessel steel using the extreme gradient boost method, International Journal of Pressure Vessels and Piping (2025) 105559. https://doi.org/10.1016/j.ijpvp.2025.105559.

[20] P. Wang, G.M.A.M. El-Fallah, A Data-driven machine learning model for radiation-induced DBTT shifts in RAFM steels, Journal of Nuclear Materials 615 (2025) 155984. https://doi.org/10.1016/j.jnucmat.2025.155984.

[21] M. Kirk, Y. Hashimoto, A. Nomoto, Application of a Machine Learning Approach Based on Nearest Neighbors to Extract Embrittlement Trends from RPV Surveillance Data, Journal of Nuclear Materials 568 (2022) 153886. https://doi.org/10.1016/j.jnucmat.2022.153886.

[22] W. ke He, S. yi Gong, X. Yang, Y. Ma, Z. feng Tong, T. Chen, Study on irradiation embrittlement behavior of reactor pressure vessels by machine learning methods, Ann. Nucl. Energy 192 (2023). https://doi.org/10.1016/j.anucene.2023.109965.

[23] P. Wang, G.M.A.M. El-Fallah, A Data-driven machine learning model for radiation-induced DBTT shifts in RAFM steels, Journal of Nuclear Materials 615 (2025) 155984. https://doi.org/10.1016/j.jnucmat.2025.155984.

[24] C. Xu, X. Liu, H. Wang, Y. Li, W. Jia, W. Qian, Q. Quan, H. Zhang, F. Xue, A study of predicting irradiation-induced transition temperature shift for RPV steels with XGBoost modeling, Nuclear Engineering and Technology 53 (2021) 2610–2615. https://doi.org/10.1016/j.net.2021.02.015.

[25] B. Bing, X. Han, L. Jia, X. He, C. Zhang, W. Yang, Influence analysis of alloy elements on irradiation embrittlement of RPV steel based on deep neural network, International Journal of Advanced Nuclear Reactor Design and Technology (2023). https://doi.org/10.1016/j.jandt.2023.03.002.

[26] C.S. Cunningham, G. Papanikos, Using machine learning to predict reactor pressure vessel embrittlement: Human factors and best practice, Journal of Nuclear Materials 623 (2026) 156416. https://doi.org/10.1016/j.jnucmat.2025.156416.

[27] R. Jacobs, T. Yamamoto, G.R. Odette, D. Morgan, Benchmarking and Assessing Models of Reactor Pressure Vessel Steel Embrittlement, Mater. Des. 267 (2026).

[28] C.S. Cunningham, S.R. Ortner, A Critical Review of Machine Learning Analyses of Reactor Pressure Vessel Embrittlement and Hardening, Journal of Nuclear Materials 616 (2025) 156027. https://doi.org/10.1016/j.jnucmat.2025.156027.

[29] G. R. Odette, T. Yamamoto, D. Klingensmith, D. Gragg, K. Fields, P. Wells, N. Almirall, UCSB MRPG-RPV: 23-1 The UCSB IVAR, ATR-2 and BR2 Irradiation Experiments and the RPV Steel Hardening Database Used in Recent Machine Learning Studies, (2023). https://doi.org/10.6084/m9.figshare.23304227.

[30] Y. -c. Liu, D. Morgan, T. Yamamoto, G.R. Odette, Characterizing the flux effect on the irradiation embrittlement of reactor pressure vessel steels using machine learning, Acta Mater. 256 (2023). https://doi.org/https://doi.org/10.1016/j.actamat.2023.119144.

[31] G.R. Odette, R. Jacobs, D. Morgan, Advanced High-Fluence Low-Flux RPV Mechanical Property Models for Extended Life: New Understanding of Flux Effects, NSUF Milestone 4 Report Project 21-24382 (2023), 2023.

[32] R.K. Nanstad, N. Almirall, P. Wells, W.L. Server, M.A. Sokolov, E.J. Long, G.R. Odette, On High-Fluence Irradiation Hardening of Nine RPV Surveillance Steels in the UCSB ATR-2 Experiment: Implications for Extended-Life Embrittlement Predictions, in: Radiation Embrittlement Trend Curves and Equations and Their Use for RPV Integrity Evaluations, ASTM International100 Barr Harbor Drive, PO Box C700, West Conshohocken, PA 19428-2959, 2023: pp. 48–64. https://doi.org/10.1520/STP164720220077.